\documentclass[11pt,a4paper]{article}
\usepackage[T1]{fontenc}
\usepackage{lmodern}
\usepackage[margin=2.5cm]{geometry}
\usepackage{amsmath,amssymb,amsthm}
\usepackage{graphicx,booktabs,array,enumitem}
\usepackage{xcolor}
\usepackage{caption}
\theoremstyle{plain}
\newtheorem{proposition}{Proposition}
\newtheorem{corollary}{Corollary}
\theoremstyle{definition}
\newtheorem{definition}{Definition}
\newtheorem{remark}{Remark}

\newcommand{\E}{\mathbb{E}}
\newcommand{\Cov}{\operatorname{Cov}}
\newcommand{\Var}{\operatorname{Var}}
\newcommand{\ind}{\perp\!\!\!\perp}
\newcommand{\T}{\top}

\title{Perfect adaptation, fluctuations and causal ordering:\\ Regime 2b for nonlinear dynamical systems}
\author{Siddhesh Desai\thanks{M.Tech.\ Student, Department of Electrical Engineering, Veermata Jijabai Technological Institute (VJTI), Mumbai, India, e-mail: skdesai\_m25@ee.vjti.ac.in}
\and Madhavi Parimi\thanks{Research Scholar, E-MC\textsuperscript{2}RC, VJTI, Mumbai, India.}
\and Navdeep Singh\thanks{IGI Research Chair Professor, E-MC\textsuperscript{2}RC, VJTI, Mumbai, India.}}
\date{}

\begin{document}
\maketitle

\begin{abstract}
Causal ordering turns the equilibrium equations of a dynamical model into two graphs: a causal ordering graph for the effects of interventions and a Markov ordering graph for the conditional independences of the equilibrium distribution. Blom and Mooij used these graphs to identify perfect adaptation and to explain why causal discovery on protein-signalling data can return edges that point the wrong way. Their analysis assumes that the system equilibrates and that all randomness comes from parameters that differ between units. We combine their graphs with Regime 2b, in which the equilibrium is normally attracting, and extend Regime 2b to nonlinear systems through normally attracting invariant manifolds and the small-noise limit. Three results follow. Stability becomes a checkable condition: their bathtub model has a unique equilibrium for every drain size, but it stops adapting at a Hopf point. Process noise adds bidirected edges, given by a Lyapunov equation, to the Markov ordering graph; we show which pairs can receive them, and in their protein model all four predicted conditional independences that we test fail once intrinsic fluctuations are about as large as the spread of equilibria across cells, which there means a coefficient of variation of about 3\%. Perfect adaptation fixes the mean of a variable but not its distribution, since the input still changes its variance, and this gives a signature of adaptation that needs no intervention. Conservation laws fit as attraction within the leaves of a foliation. We work through the bathtub, viral-infection, Ras--Raf--Mek--Erk and enzyme examples of Blom and Mooij, and the two adapting three-node reaction networks of Ma et al.\ that they discuss, with these tools, and we state the consequences for constraint-based causal discovery.
\end{abstract}

\section{Orientation}
Fill a bathtub with the tap running at a fixed rate and the plug half open. The water level rises until the outflow through the drain matches the inflow, and then it stays put. Now widen the drain. For a while more water leaves than enters, the level falls, the pressure at the drain falls with it, and the outflow drops back. When things settle, the outflow is exactly the inflow again. It has to be, because a steady water level means that what goes in comes out. The size of the drain changed the level, but at equilibrium it did not change the outflow at all. This is perfect adaptation: a variable responds to a persistent change in its input and then returns to where it was. In engineering terms the water level acts as an integrator of the mismatch between inflow and outflow, and robust perfect adaptation is generally achieved through integral feedback of this kind [18]. In the companion paper such integral states are the sinks of the equilibrium causal ordering [15].

Iwasaki and Simon used this bathtub to discuss causal ordering [9]. Blom and Mooij made the discussion precise [2]. From the equilibrium equations they build a causal ordering graph, which says what an intervention changes once the system has settled, and a Markov ordering graph, which says which variables are conditionally independent in the equilibrium distribution. From the dynamic equations they build a dynamic causal ordering graph, which says which variables respond at all. A variable that is reached by the input in the dynamic graph but not in the equilibrium graph perfectly adapts. Their examples include a viral infection with an immune response and the Ras--Raf--Mek--Erk signalling pathway, and they use the last one to explain why causal discovery on the protein data of Sachs et al.\ [12] sometimes points edges against the biological consensus.

Their theorem rests on a condition that is part of their definition of perfect adaptation rather than one of its listed hypotheses: the system has to equilibrate. The equilibrium distribution they work with is also of a particular kind. Each unit, a cell or a bathtub, draws its parameters at random and then settles exactly, so the spread in the data is the spread of equilibria across units. Three questions are left open by this setting, and they are the three questions that Regime 2b of the companion paper [15] was built to answer.
\begin{enumerate}
\item \emph{Does the system settle?} Widen the bathtub drain far enough and, with the lags in the model, the outflow starts to oscillate with growing amplitude. The equilibrium equations still have a unique solution, and the graphs of Blom and Mooij are unchanged, but nothing adapts.
\item \emph{How does it fluctuate while it is settled?} A real tap does not deliver water at a perfectly constant rate, and a real cell does not make proteins at a perfectly constant rate. Small fluctuations around the equilibrium are correlated through the feedback loop, and these correlations are not in the Markov ordering graph. They break some of its predicted independences.
\item \emph{How long is ``long enough''?} Data are taken at some time after a stimulus. Whether that time counts as equilibrium depends on how fast the loop relaxes, and that rate can be very small.
\end{enumerate}
Regime 2a, in the language of [15], is the condition that the equilibrium equations have a unique solution; it is the setting of causal ordering and of cyclic structural causal models [1, 3]. Regime 2b asks in addition that the equilibrium attract. For linear systems the companion paper shows that this gives a stationary covariance from the Lyapunov equation, which appears as bidirected edges in the causal graph. Here we carry Regime 2b to nonlinear systems, using the geometry of normally attracting invariant manifolds (NAIMs) and the small-noise limit, and we combine it with the graphs of Blom and Mooij. Each of their examples changes in a specific way, and Section 8 works all six of them through.

\subsection{What this paper adds}
\begin{itemize}
\item A local definition of Regime 2b for nonlinear models, and a persistence result that turns approximate perfect adaptation, such as that obtained from saturation approximations, into near-perfect adaptation of the exact model (Section 4).
\item A structural rule for where process noise can place bidirected edges, and a mixed ordering graph that adds these edges, and the inputs that modulate them, to the Markov ordering graph (Section 5).
\item The observation that perfect adaptation fixes the mean of a variable but not its distribution, with a test for adaptation that uses only variation in the input (Section 6).
\item Regime 2b for systems with conservation laws, where it becomes attraction within each leaf of the foliation by conserved quantities (Section 7).
\item Worked analyses of the bathtub, viral-infection, protein-pathway, enzyme and two reaction-network models (Section 8), a summary of what each adds to the analysis of Blom and Mooij (Section 8.7), and the consequences for constraint-based causal discovery (Section 9).
\item For the incoherent feedforward network, which Theorem 1 of [2] cannot certify, a rewriting of the equilibrium equations under which the certificate applies, and for both reaction networks the finding that the rate of adaptation scales with the input and vanishes as the input does (Sections 8.5 and 8.6).
\end{itemize}

\section{Two frameworks}
\subsection{Causal ordering and the graphs of Blom and Mooij}
Simon's causal ordering [14] takes a set of equations and the variables that appear in them, finds a perfect matching between the two, orients each equation towards its matched variable and collapses the strongly connected components. Blom, van Diepen and Mooij turned this into a theory of what such a system implies for interventions and for conditional independences [1]. The output is a causal ordering graph, a directed graph whose nodes are clusters of variables and equations; a soft intervention on an equation, or a perfect intervention on a cluster, can affect only the variables reachable from it. From the causal ordering graph one reads off a Markov ordering graph on the variables alone, whose d-separations imply conditional independences of the solution when the exogenous variables are independent.

For a model of first-order differential equations, Blom and Mooij apply the algorithm twice [2]. Setting the derivatives to zero gives the equilibrium equations and hence the equilibrium causal ordering and Markov ordering graphs. Keeping the derivatives and pairing each variable with its own equation gives the dynamic causal ordering graph. Their Theorem 1 states that if the input reaches a variable in the dynamic graph but not in the equilibrium graph, then that variable perfectly adapts; convergence to equilibrium is part of their definition of perfect adaptation. They then show that the Markov ordering graph of a perfectly adapted system need not have a causal reading. In the protein pathway, for example, the Markov ordering graph has a directed path from Mek to Raf even though Raf activates Mek.

\subsection{Regime 2a and Regime 2b}
The companion paper [15] separates two conditions on a feedback block $\dot x=Ax+Hx_s+Bw$. Regime 2a requires $A$ to be nonsingular, so that the equilibrium is unique and the block can be condensed; this is the condition of cyclic structural causal models and of causal ordering. Regime 2b requires $A$ to be Hurwitz, so that the equilibrium attracts. Regime 2b implies Regime 2a but not conversely, and the difference matters: a block in Regime 2a can sit at a Hopf point, where its equilibrium is well defined and never reached. Under Regime 2b and white-noise forcing the block has a stationary covariance $P$ solving
\begin{equation}
AP+PA^\T+BB^\T=0,
\end{equation}
and this covariance appears as bidirected edges between the variables the block touches. The confounding gain $\|\Pi\|=\eta/(2|\alpha|)$ bounds how large those edges can be, with $\alpha$ the spectral abscissa of $A$ and $\eta\ge1$ a measure of non-normality.

\subsection{What each leaves out}
The two frameworks are complementary. Blom and Mooij handle nonlinear equations, conservation laws (through an extended causal ordering for systems without a perfect matching), conditional independence rather than covariance, and causal discovery on real data. Their treatment is an equilibrium treatment: convergence is assumed, and the randomness is that of parameters drawn once per unit. The companion paper treats convergence, fluctuations and time scales, but only for linear blocks and only in terms of covariances. The rest of this paper combines the two.

\section{Setting}
We consider a population of units, each described by
\begin{equation}
dX=F(X;u,\theta)\,dt+\sigma G\,dW,
\end{equation}
with state $X\in\mathbb R^n$, an input $u$ held constant, unit-specific parameters $\theta$ drawn independently from a distribution $p(\theta)$, a standard Wiener process $W$ and a noise level $\sigma\ge0$. The noise enters the states in a set $\mathcal N\subseteq\{1,\dots,n\}$, the rows of $G$ that are not zero. Some coordinates may be static, given by algebraic equations such as $X_I=U_I$ in the bathtub; they carry no process noise. With $\sigma=0$ this is the setting of Blom and Mooij: each unit settles at its own equilibrium $x^*(u,\theta)$, and the data are a sample of those equilibria. With $\sigma>0$ each unit also fluctuates. We write
\[
J(u,\theta)=\frac{\partial F}{\partial x}\bigl(x^*(u,\theta);u,\theta\bigr)
\]
for the Jacobian at the equilibrium, and $\alpha(u,\theta)$ for its spectral abscissa, the largest real part of its eigenvalues. Where we report a noise intensity, it is $\sigma^2$ with $GG^\T$ as stated in each example.

\section{Regime 2b for nonlinear systems}
\begin{definition}[Regimes 2a and 2b, local form]
An equilibrium $x^*$ of (2) with $\sigma=0$ is in Regime 2a if $J$ is nonsingular, and in Regime 2b if $J$ is Hurwitz.
\end{definition}
Regime 2a here is the local version of unique solvability: by the implicit-function theorem, a nonsingular $J$ makes $x^*$ an isolated equilibrium that depends smoothly on $(u,\theta)$. Blom and Mooij require unique solvability with respect to the causal ordering graph, which is a global statement about the equilibrium equations. Regime 2b says that $x^*$ is normally attracting. An attracting equilibrium is the simplest NAIM, a manifold of dimension zero, and the general NAIM picture, in which a manifold of slow states attracts the fast ones, reduces to it when everything is fast [7, 15]. The definition is local; Section 10 comments on what it does not cover.

\begin{proposition}[Persistence]
Let $x^*$ be in Regime 2b for the vector field $F$, and let $F_\varepsilon$ be a family with $\|F_\varepsilon-F\|_{C^1}\le\varepsilon$ near $x^*$. For $\varepsilon$ small enough, $F_\varepsilon$ has a unique equilibrium $x^*_\varepsilon$ near $x^*$, it is in Regime 2b, and $|x^*_\varepsilon-x^*|=O(\varepsilon)$. In particular, if a coordinate $x^*_v$ does not depend on the input $u$ for $F$, then for $F_\varepsilon$ it depends on $u$ only at order $\varepsilon$.
\end{proposition}
\begin{proof}
The implicit-function theorem applied to $(x,\varepsilon)\mapsto F_\varepsilon(x)$ at $(x^*,0)$, with nonsingular $J$, gives a unique nearby zero, Lipschitz in $\varepsilon$. The Jacobian at $x^*_\varepsilon$ is within $O(\varepsilon)$ of $J$, and eigenvalues depend continuously on the matrix, so it stays Hurwitz. The last statement follows by applying the bound at two values of $u$.
\end{proof}
Blom and Mooij obtain exact perfect adaptation in the reaction network and the protein pathway from a saturation approximation, in which a Michaelis--Menten term is replaced by its zero-order limit. The exact model differs from the approximate one by a term of the order of the small Michaelis constant $K$. Proposition 1 says that, provided the approximate model is in Regime 2b, the exact model adapts to within $O(K)$. Without Regime 2b there is no such guarantee. Sections 8.3, 8.5 and 8.6 check this numerically.

\begin{proposition}[Small-noise law]
Let $x^*$ be in Regime 2b and let $P$ solve
\begin{equation}
JP+PJ^\T+GG^\T=0.
\end{equation}
As $\sigma\to0$, the law of $(X-x^*)/\sigma$ for a unit started near $x^*$ converges, over times that are long compared with $1/|\alpha|$ but short compared with the exponentially long times of escape from the basin of $x^*$, to the Gaussian law $N(0,P)$. If $x^*$ is the only attractor and $F$ is confining, the same holds for the stationary law. The mean satisfies $\E X=x^*+O(\sigma^2)$.
\end{proposition}
This is the linear-noise approximation of van Kampen [17]; the time scales of escape are those of Freidlin and Wentzell [8]. We use it, and do not reprove it. Regime 2b is exactly what it needs: if $J$ is not Hurwitz and the noise reaches the critical or unstable modes, (3) has no solution that is a covariance, and the expansion fails.

The second-order term of the mean is set by the curvature of $F$. Write $D^2F[P]$ for the vector with components $\sum_{k,l}(\partial^2F_i/\partial x_k\partial x_l)P_{kl}$. At stationarity $\E F(X)=0$, and expanding $F$ to second order about $x^*$ gives
\[
\E X=x^*-\tfrac{\sigma^2}{2}\,J^{-1}D^2F[P]+O(\sigma^3).
\]
The shift vanishes when $F$ is linear in $x$, and its $v$-th component is the term $\sigma^2m_v$ of Proposition 4 below. For the scalar model $\dot x=-(x+0.8x^2+0.6x^3)$ with additive noise of size $\sigma$, the exact shift divided by this prediction is 0.69, 0.92, 0.98 and 0.995 at $\sigma=0.6$, 0.3, 0.15 and 0.075.

For a population of units, the law of total covariance gives
\begin{equation}
\Cov X=\Cov_\theta\bigl(\E[X\mid\theta]\bigr)+\E_\theta\bigl(\Cov[X\mid\theta]\bigr)=\Cov_\theta x^*(u,\theta)+\sigma^2\,\E_\theta P(u,\theta)+O(\sigma^3)+O(\sigma^2)\,\Delta,
\end{equation}
where $\Delta$ collects the cross terms between $x^*(\theta)$ and the $O(\sigma^2)$ shift of the mean; $\Delta$ vanishes when $F$ is linear in $x$. The first term is the spread of equilibria that Blom and Mooij analyse. The second is the fluctuation term that Regime 2b adds. Which of the two dominates is an empirical matter, and the examples show that the second need not be large to matter.

\section{The mixed ordering graph}
The Markov ordering graph describes the first term of (4). The second term has its own structure, which can be read off the sparsity of $J$.

\begin{definition}[Dynamic influence graph]
The dynamic influence graph $\mathcal D$ has a node for each state and an edge $k\to i$ whenever $\partial F_i/\partial x_k$ is not identically zero. A state $k$ is a noisy ancestor of $i$ if $k\in\mathcal N$ and there is a directed path from $k$ to $i$ in $\mathcal D$, or $k=i\in\mathcal N$.
\end{definition}
The dynamic influence graph is the graph of the Jacobian. Collapsing its strongly connected components gives the dynamic causal ordering graph of Blom and Mooij, up to the treatment of inputs.

\begin{proposition}[Where the bidirected edges are]
If states $i$ and $j$ have no common noisy ancestor in $\mathcal D$, then $P_{ij}=0$ for every value of $(u,\theta)$ in Regime 2b.
\end{proposition}
\begin{proof}
Under Regime 2b the solution of (3) is $P=\int_0^\infty e^{Jt}GG^\T e^{J^\T t}\,dt$, so
\[
P_{ij}=\sum_{k,l}\int_0^\infty[e^{Jt}]_{ik}\,(GG^\T)_{kl}\,[e^{Jt}]_{jl}\,dt.
\]
The entry $(GG^\T)_{kl}$ is zero unless $k,l\in\mathcal N$. The entry $[e^{Jt}]_{ik}=\sum_{m\ge0}t^m[J^m]_{ik}/m!$ is zero for all $t$ unless there is a directed walk from $k$ to $i$ in $\mathcal D$, because $[J^m]_{ik}$ is a sum over walks of length $m$. If $GG^\T$ is diagonal, every term needs a single $k\in\mathcal N$ with walks to both $i$ and $j$. If $GG^\T$ has off-diagonal entries, a common noisy ancestor is to be read with $k$ and $l$ joined when $(GG^\T)_{kl}\ne0$; the argument is the same.
\end{proof}

\begin{remark}[The converse is generic]
$P_{ij}$ is a rational function of the nonzero entries of $J$ and $G$, because (3) is a linear system for $P$. It therefore either vanishes identically or vanishes only on a proper algebraic subset of parameter space. When every state has a self-loop in $\mathcal D$, a realisation with negative diagonal and positive off-diagonal entries makes $e^{Jt}$ entrywise nonnegative and positive along every path, so $P_{ij}>0$ whenever $i$ and $j$ have a common noisy ancestor. In that case the converse of Proposition 3 holds for almost all parameter values. This sufficient condition fails in two of our main examples: the water level of the bathtub and the saturated Erk of the protein pathway have no self-loop. The argument also treats the nonzero entries of $J$ as free, whereas in a given model they are functions of $(u,\theta)$ with fixed signs, and the set of Jacobians a model can produce could lie inside the zero set of $P_{ij}$. For these reasons the nonzero entries have to be checked model by model, by solving (3). In every example below, all the entries allowed by Proposition 3 are nonzero; this was checked numerically.
\end{remark}

\begin{corollary}[Feedback loops are fully confounded]
If a strongly connected component of $\mathcal D$ contains a noisy state, then every pair of states in that component is joined by a bidirected edge, generically.
\end{corollary}
\begin{proof}
Every state in a strongly connected component is reachable from every other, so the noisy state is a common noisy ancestor of every pair.
\end{proof}
The input $u$ has a second effect that the graph must show. It moves the equilibrium, and Blom and Mooij record that through the Markov ordering graph. It also enters $J$, and through (3) it changes $P$ for every state in the component where it enters. This is a change of the second moments, and it can occur when the first moment does not move at all.

\begin{definition}[Mixed ordering graph]
The mixed ordering graph of (2) is the Markov ordering graph of the equilibrium equations, with two kinds of edge added: (i) a bidirected edge $i\leftrightarrow j$ for every pair of states with a common noisy ancestor in $\mathcal D$; (ii) a modulation edge $u\dashrightarrow i$ from an input or parameter $u$ to every state $i$ for which $P_{ii}$ depends on $u$. Since $P$ depends on $u$ only through $J$, which depends on $u$ directly or through $x^*(u,\theta)$, these states lie downstream, in $\mathcal D$, of a noisy state whose row of $J$ depends on $u$.
\end{definition}
At $\sigma=0$ the added edges carry no weight and the mixed ordering graph reduces to the Markov ordering graph. For $\sigma>0$ we read conditional independences off it by m-separation, treating modulation edges as directed edges. We do not prove a global Markov property for this graph: the law of $X$ is a mixture over $\theta$ of approximately Gaussian laws, and a general proof would need more than the local expansion of Proposition 2. What the definition gives is the list of independences predicted by the Markov ordering graph that are no longer protected once fluctuations are present. It does not say how strong the added dependences are; Section 8.5 gives an example in which a predicted bidirected edge is too weak to detect. Section 8 tests these statements one by one.

\section{Perfect adaptation fixes the mean, not the law}
\begin{proposition}
Suppose the equilibrium coordinate $x^*_v(u,\theta)$ does not depend on $u$, and the equilibrium is in Regime 2b for the values of $u$ considered. Then
\[
\E[X_v\mid\theta,u]=x^*_v(\theta)+\sigma^2m_v(u,\theta)+o(\sigma^2),\qquad \Var[X_v\mid\theta,u]=\sigma^2P_{vv}(u,\theta)+o(\sigma^2),
\]
where $\sigma^2m_v$ is the second-order shift of the mean, which vanishes when $F$ is linear in $x$.
\begin{enumerate}[label=(\roman*)]
\item If $P_{vv}$ depends on $u$, then for small $\sigma>0$ the variable $X_v$ is not conditionally independent of $u$ given $\theta$, even though its equilibrium value is.
\item Suppose also that $\theta$ is independent of $u$. If $V_v(u)=\E_\theta P_{vv}(u,\theta)+2\Cov_\theta\bigl(x^*_v(\theta),m_v(u,\theta)\bigr)$ depends on $u$, then for small $\sigma>0$ the variable $X_v$ is not independent of $u$.
\end{enumerate}
\end{proposition}
\begin{proof}
The first two statements are Proposition 2 applied at each $(u,\theta)$. For (i), if $X_v$ were independent of $u$ given $\theta$, then $\Var[X_v\mid\theta,u]$ would not depend on $u$, which contradicts the dependence of $P_{vv}$ on $u$ for small $\sigma$. For (ii), the law of total variance gives $\Var[X_v\mid u]=\Var_\theta x^*_v(\theta)+\sigma^2V_v(u)+o(\sigma^2)$, because $\theta$ does not depend on $u$. If $X_v$ were independent of $u$, this variance would not depend on $u$, and neither would its $\sigma^2$ coefficient $V_v(u)$.
\end{proof}
Statement (i) does not imply (ii): the dependence of $P_{vv}$ on $u$ can average out over $\theta$. Data pooled over units test (ii). The same expansion shows that, in a nonlinear model, the mean of an adapted variable is fixed by the input only up to the $O(\sigma^2)$ term $\E_\theta m_v(u,\theta)$, which may depend on $u$.

The dependence of $P_{vv}$ on $u$ is the generic case. In a perfectly adapted system the input changes the equilibrium of the other states in the loop, and hence the Jacobian of the loop, and hence the covariance. The dependence is often strong. Near a loss of Regime 2b, $P$ grows like $1/|\alpha|$, so the variance of an adapted variable can change by orders of magnitude while its mean stays fixed (Sections 8.1, 8.2, 8.5 and 8.6). The reason is an identity of the companion paper [15]: if $\bar w^\T J=\lambda\bar w^\T$, multiplying (3) by $\bar w^\T$ on the left and by $w$ on the right gives $\bar w^\T Pw=\|G^\T w\|^2/(2|\operatorname{Re}\lambda|)$, so the variance along the slowest left eigenvector grows without bound as $\operatorname{Re}\lambda\to0$, unless the noise misses that direction.

\begin{corollary}[A signature of adaptation]
Across levels of an input $u$, a variable whose mean does not change but whose variance does is consistent with perfect adaptation in Regime 2b; a variance that grows steeply as $u$ moves in one direction indicates an approaching loss of Regime 2b.
\end{corollary}
This test uses only data at several levels of the input, with no intervention on the system's equations. It complements the result of Blom and Mooij that detects adaptation from a soft intervention with a known target [2]. It is a consistency check and not an identification result: a non-adapting variable could have an input-independent mean by coincidence. Correlation-based independence tests do not see it, because the dependence is in the second moment.

\section{Conservation laws}
Some systems conserve quantities. In the basic enzyme reaction the total enzyme $C+E$ is constant. If $c^\T F(x)\equiv0$ for $L$ independent vectors $c_1,\dots,c_L$, the Jacobian has at least $L$ zero eigenvalues at every equilibrium, so Definition 1 fails as stated. Blom et al.\ handle this in the equilibrium equations by adding the conservation equations, which gives an extended causal ordering [1, 2]. The dynamic counterpart is a foliation. The level sets $\{x:c_l^\T x=\gamma_l\}$ are invariant, and the dynamics on each leaf is an ordinary system with fewer states.

\begin{definition}[Regime 2b on leaves]
Let $V$ be a matrix whose columns span the common null space of $c_1^\T,\dots,c_L^\T$, the tangent space of the leaves, and let $\bar J=V^+JV$ be the Jacobian restricted to that space. The equilibrium is in Regime 2a on its leaf if $\bar J$ is nonsingular and in Regime 2b on its leaf if $\bar J$ is Hurwitz.
\end{definition}
In NAIM terms, the equilibria for the different values of the conserved quantities form a manifold of dimension $L$, made of equilibria, and Regime 2b on leaves says that this manifold is normally attracting. It is a NAIM whose own dynamics are trivial. If the noise respects the conservation laws, as noise from individual reactions does, the fluctuations stay in the leaf, and their stationary covariance is $V\bar PV^\T$ with $\bar J\bar P+\bar P\bar J^\T+\bar G\bar G^\T=0$ and $\bar G=V^+G$. All the results of Sections 4--6 then apply on the leaf.

\section{Worked examples}
We use the models and parameter values of Blom and Mooij [2]. Process noise enters every dynamic state with unit intensity, $GG^\T=I$, unless stated otherwise; the quantities reported are therefore per unit noise intensity, and only their relative sizes matter. Conditional independences are tested with Spearman partial correlations and a Fisher $z$ test, as in their paper. The scripts are listed in the reproducibility note at the end.

\subsection{The bathtub}
The model is
\[
X_I=U_I,\quad \dot X_D=U_1(X_I-X_O),\quad \dot X_P=U_2(gU_3X_D-X_P),\quad \dot X_O=U_4(U_5I_KX_P-X_O),
\]
with inflow $X_I$, water level $X_D$, pressure $X_P$, outflow $X_O$ and drain size $I_K$. It is linear in the states, so Propositions 2 and 4 hold exactly. The equilibrium is $X_O^*=U_I$, independent of $I_K$, and the graphs of Blom and Mooij certify perfect adaptation of the outflow. Figure 1 shows the dynamic influence graph, their Markov ordering graph and the mixed ordering graph.

\begin{figure}[t]
\centering
\includegraphics[width=451.2pt]{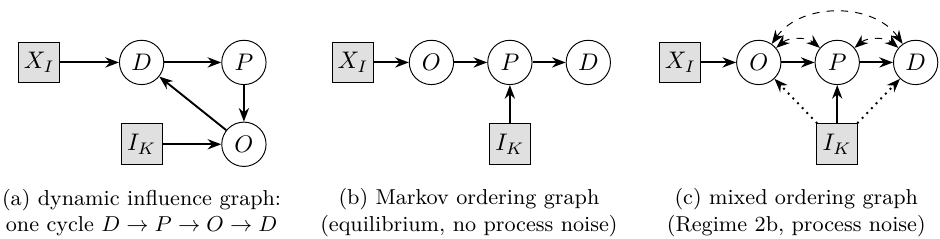}
\caption{The bathtub. (a) Dynamic influence graph: level, pressure and outflow form one feedback cycle; grey boxes are inputs. (b) Markov ordering graph of the equilibrium equations [2]. (c) Mixed ordering graph: the cycle carries process noise, so every pair of its states is joined by a bidirected edge (dashed), and the drain size modulates the fluctuations of all three (dotted; the modulation of $P$ is drawn on top of its directed edge).}
\end{figure}

\begin{figure}[t]
\centering
\includegraphics[width=455.5pt]{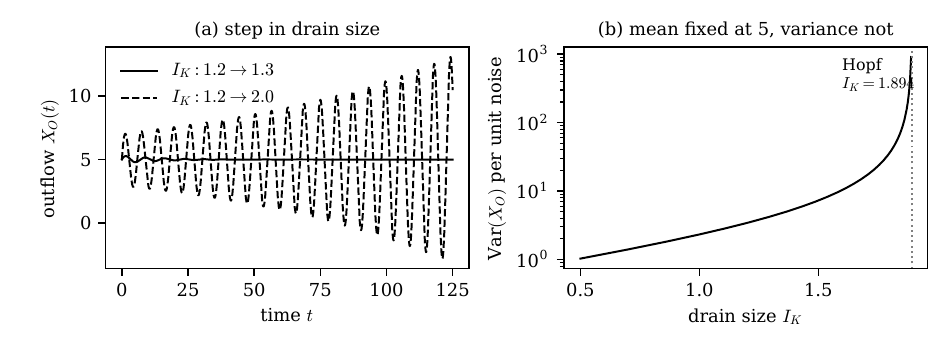}
\caption{The bathtub. (a) Outflow after a step in drain size from 1.2: to 1.3 it adapts; to 2.0, beyond the Hopf point, it oscillates with growing amplitude, although the equilibrium equations still give $X_O^*=5$. The linear model lets the outflow go negative, which a real bathtub cannot do; the point is the loss of adaptation. (b) Stationary variance of the outflow under unit process noise. The mean is 5 for every drain size, while the variance rises from 1.65 at $I_K=0.8$ to 912 at $I_K=1.89$.}
\end{figure}

\emph{Regime 2b.} The Jacobian of $(X_D,X_P,X_O)$ has characteristic polynomial $s^3+(U_2+U_4)s^2+U_2U_4s+U_1U_2U_4gU_3U_5I_K$. By the Routh criterion it is Hurwitz if and only if $(U_2+U_4)U_2U_4>U_1U_2U_4gU_3U_5I_K$, that is, $I_K<(U_2+U_4)/(U_1gU_3U_5)$. With the values of [2] this bound is $I_K=1.894$; at the bound the eigenvalues are $\pm j$ and $-2$, a Hopf point. The equilibrium equations have a unique solution for every $I_K>0$, so the model is in Regime 2a throughout. For $I_K=2.0$ the spectral abscissa is $+0.011$, and after a step from $I_K=1.2$ the outflow oscillates with growing amplitude and never adapts (Figure 2(a)). In control terms the cycle $D\to P\to O\to D$ is a negative feedback loop with open-loop transfer function $L(s)=K/\bigl(s(s+U_2)(s+U_4)\bigr)$, $K=U_1U_2U_4gU_3U_5I_K$, and the bound fixes its gain margin: the loop gain can grow by the factor $1.894/I_K$ before the outflow oscillates, which gives 2.37 at $I_K=0.8$, 1.58 at 1.2 and 1.05 at 1.8. The simulations of [2] use $I_K\le1.3$, where the decay rate is at least 0.070. In the population used below, with each $U_i$ within $\pm10\%$ of its value, the bound is at least 1.394, so every unit is in Regime 2b, but the slowest unit relaxes at rate 0.016.

\emph{Fluctuations.} Per unit noise intensity, $\Var X_O$ is 1.65 at $I_K=0.8$, 3.42 at 1.2, 36.4 at 1.8 and 912 at 1.89 (Figure 2(b)). Each value is the squared $H_2$ norm of the closed loop from the noise inputs to the outflow, and it diverges at the Hopf point, where the loop loses its damping. By Proposition 4 the outflow is not independent of the drain size once there is process noise, although its equilibrium value is.

\begin{table}[t]
\centering
\caption{Bathtub: predicted independences of the Markov ordering graph, tested on 4000 units (Spearman partial correlation $r$, two-sided $p$).}
\small
\begin{tabular}{lccc}
\toprule
Statement & no noise & intensity 0.01 & intensity 0.05\\
\midrule
$I_K\ind X_O$ (correlation) & $-0.022$ (0.16) & $-0.013$ (0.41) & $-0.005$ (0.75)\\
$X_I\ind X_P\mid X_O$ & n/a$^a$ & 0.058 ($2\times10^{-4}$) & 0.082 ($2\times10^{-7}$)\\
$X_I\ind X_D\mid X_P$ & 0.003 (0.83) & 0.020 (0.22) & 0.035 (0.03)\\
$X_O\ind X_D\mid X_P$ & 0.003 (0.83) & $-0.142$ ($2\times10^{-19}$) & $-0.370$ ($2\times10^{-133}$)\\
$I_K$ versus $|X_O-X_I|$ & n/a & 0.189 ($10^{-33}$) & 0.189 ($10^{-33}$)\\
\bottomrule
\multicolumn{4}{c}{\footnotesize $^a$Without noise $X_O=X_I$, so the partial correlation given $X_O$ is undefined.}
\end{tabular}
\end{table}

\emph{Conditional independences.} We drew 4000 units with $I_K$ uniform on $[0.8,1.3]$, $U_I$ uniform on $[4.5,5.5]$ and each of $U_1,\dots,U_5$ within $\pm10\%$ of its value in [2], and tested the independences predicted by the Markov ordering graph. Because the model is linear, the stationary law of each unit is exactly Gaussian with mean $x^*$ and covariance $\sigma^2P$, and we sampled it directly, with the same standard normal draws at every noise level. Table 1 gives the results. Without process noise all of them hold, except that $X_I\ind X_P\mid X_O$ cannot be tested, because $X_O=X_I$ exactly. With noise of intensity 0.01, whose standard deviation is about a quarter of the parameter spread for level and pressure and about half for the outflow, $X_O\ind X_D\mid X_P$ fails clearly, and $X_I\ind X_P\mid X_O$ fails at the 1\% level. At intensity 0.05 these two fail more strongly, and $X_I\ind X_D\mid X_P$ gives $p=0.03$, a failure at the 5\% level but not at the 1\% level. The marginal $I_K\ind X_O$ survives a correlation test at every noise level, but the rank correlation between $I_K$ and $|X_O-X_I|$, the size of the outflow fluctuation, is 0.189 ($p=10^{-33}$) at both intensities. In a linear model $X_O-X_I=\sigma Z$ with the law of $Z$ independent of $\sigma$, so this rank correlation cannot depend on the noise level. Each failure matches an open path in the mixed ordering graph of Figure 1(c). For example, on $X_I\to O\leftrightarrow D$ the outflow is a collider, and conditioning on its descendant $P$ opens the path.

\emph{Sampling faster than the loop.} The bidirected edges of Figure 1(c) describe states observed in snapshots that are far apart compared with the relaxation time of the loop. If the same unit is observed at intervals $\Delta$, then $X(t+\Delta)$ given $X(t)$ is Gaussian with covariance $\sigma^2\Sigma(\Delta)$, where
\[
\Sigma(\Delta)=\int_0^\Delta e^{Js}GG^\T e^{J^\T s}\,ds=P-e^{J\Delta}Pe^{J^\T\Delta}.
\]
As $\Delta\to0$, $\Sigma(\Delta)=GG^\T\Delta+O(\Delta^2)$, which is diagonal when the noise sources are independent. Conditioned on the previous sample, the shared part of the fluctuations is then carried by the lagged directed edges of the dynamic influence graph, and the bidirected edges disappear. As $\Delta\to\infty$, $\Sigma(\Delta)\to P$ and the snapshot picture returns. Table 2 gives the correlations at $I_K=1.2$, where the slowest relaxation time is 11.9. At $\Delta=0.01$ they are below 0.01 in magnitude. At $\Delta=1$ the correlation of level and pressure is still 0.50, and at $\Delta=5$ the values are close to those of the snapshot. The sampling interval therefore has to be small compared with the fastest time scale of the loop, not only the slowest.

Faster sampling removes only this induced confounding. It does not remove dependence through states that are not measured, through noise sources shared between states (off-diagonal entries of $GG^\T$), or through the spread of parameters across units, which is the part described by the Markov ordering graph and needs long series from each unit to resolve. It also requires repeated measurements of the same unit, which snapshot data in which each cell is measured once, such as [10, 12], do not provide.

\emph{What the framework adds for the bathtub.} The analysis of [2] rests on the equilibrium equations, and it answers what holds once every tub has settled and tubs differ only in their parameters. The outflow perfectly adapts, the causal ordering graph says what an intervention changes after settling, and the Markov ordering graph $X_I\to O\to P\to D$, with $I_K\to P$, gives the conditional independences across a population of tubs, although it runs against the physical direction from level to outflow. Regime 2b uses the dynamics, the stability and the fluctuations around the equilibrium, and it answers whether a tub settles, how fast, and what the data look like when it is perturbed while settled. Table 3 sets the two side by side.

\begin{table}[t]
\centering
\caption{Bathtub at $I_K=1.2$: correlation of the one-step prediction errors of the three dynamic states, given the previous sample, against the sampling interval $\Delta$. The snapshot row is the stationary correlation.}
\small
\begin{tabular}{lccc}
\toprule
Sampling interval $\Delta$ & level--outflow & pressure--outflow & level--pressure\\
\midrule
0.01 & $-0.005$ & 0.005 & 0.006\\
0.1 & $-0.050$ & 0.044 & 0.059\\
1 & $-0.163$ & 0.243 & 0.499\\
5 & 0.058 & 0.627 & 0.692\\
20 & 0.095 & 0.682 & 0.719\\
snapshot & 0.097 & 0.685 & 0.720\\
\bottomrule
\end{tabular}
\end{table}

\begin{table}[t]
\centering
\caption{The bathtub read through the equilibrium graphs of [2] and through Regime 2b.}
\small
\begin{tabular}{@{}>{\raggedright}p{3.0cm}>{\raggedright}p{4.6cm}>{\raggedright\arraybackslash}p{6.0cm}@{}}
\toprule
Question & Equilibrium graphs [2] & Regime 2b (this paper)\\
\midrule
Does the outflow adapt? & Yes, for every $I_K>0$; the graphs do not change with $I_K$. & Only for $I_K<(U_2+U_4)/(U_1gU_3U_5)=1.894$; beyond this Hopf point the outflow oscillates with growing amplitude.\\[2pt]
How long until equilibrium? & Not addressed; convergence is assumed. & Set by the decay rate: at least 0.070 at the nominal values with $I_K\le1.3$, and 0.016 (time constant 64) for the slowest tub when each $U_i$ varies by $\pm10\%$.\\[2pt]
Which independences hold? & Those of the Markov ordering graph, exact at equilibrium. & Those of the mixed ordering graph: with process noise, $X_O\ind X_D\mid X_P$ and $X_I\ind X_P\mid X_O$ fail at intensity 0.01, and $X_I\ind X_D\mid X_P$ at intensity 0.05 and the 5\% level (Table 1).\\[2pt]
Does $I_K$ affect the outflow? & No; its equilibrium value is fixed. & Not its mean, but its variance, which rises from 1.65 at $I_K=0.8$ to 912 at $I_K=1.89$ per unit noise; the size of the fluctuation correlates with $I_K$ ($r=0.189$, $p\approx10^{-33}$) while a correlation test of the outflow itself sees nothing.\\[2pt]
Can the noise-induced dependence be removed? & Not addressed. & Yes, by sampling the same tub at intervals short compared with the loop (Table 2); the spread of parameters across tubs remains.\\
\bottomrule
\end{tabular}
\end{table}

\subsection{The viral infection model}
Target cells $X_T$, infected cells $X_I$ and an immune response $X_E$ obey [2, 5]
\[
\dot X_T=I_\sigma-d_TX_T-\beta X_TX_I,\qquad \dot X_I=(f\beta X_T-d_I-kX_E)X_I,
\]
\[
\dot X_E=(aX_I-d_E)X_E,
\]
with supply rate $I_\sigma$ of target cells. On the branch with an active immune response, $X_I^*=d_E/a=2.5$ for every $I_\sigma$, and $X_I$ perfectly adapts.

\begin{figure}[t]
\centering
\includegraphics[width=455.5pt]{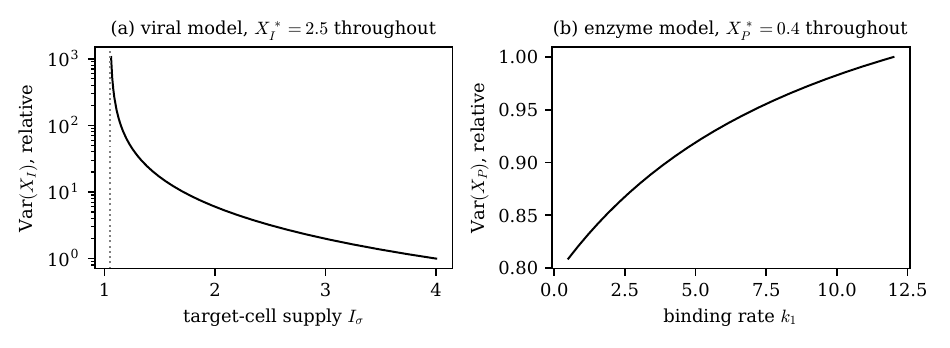}
\caption{Adapted variables keep their mean and change their variance. (a) Viral model: stationary variance of infected cells relative to its value at $I_\sigma=4$; the immune branch ends at $I_\sigma=1.05$, where the variance diverges. (b) Enzyme model on its leaf: stationary variance of the product relative to its value at $k_1=12$. In both panels the equilibrium value of the variable does not depend on the input.}
\end{figure}

\emph{Regime 2b and the end of the branch.} The immune branch has $X_E^*=(f\beta X_T^*-d_I)/k$, which is positive only for $I_\sigma>(d_I/f\beta)(d_T+\beta d_E/a)=1.05$. On that branch the Jacobian is Hurwitz throughout, but its spectral abscissa tends to zero at the end of the branch. It is $-0.017$ at $I_\sigma=1.1$, the lowest value simulated in [2], which gives a relaxation time of 58, and $-0.184$ at $I_\sigma=1.6$. Below $I_\sigma=1.05$ the system settles on the branch $X_E=0$, which is attracting, and there, with these parameter values, $X_I^*=(3I_\sigma-0.9)/0.9$ depends on the input: at $I_\sigma=0.8$ it is 1.67. Adaptation ends at a transcritical exchange of stability. The equilibrium equations of [2] describe only the positive branch and cannot show the change.

\emph{Fluctuations.} The variance of the adapted variable $X_I$ falls by a factor of 205 between $I_\sigma=1.1$ and $I_\sigma=4$ (Figure 3(a)), while its mean stays at 2.5.

\emph{The mean under noise.} The value 2.5 is the equilibrium value, and it is exact. As noted after Proposition 4, the stationary mean of an adapted variable in a nonlinear model can differ from its equilibrium value at order $\sigma^2$, and the viral model shows the size of this correction. Taking expectations in the equation for $X_E$ at stationarity, with additive noise, gives $\E[(aX_I-d_E)X_E]=0$, so that
\[
\E X_I=\frac{d_E}{a}-\frac{\Cov(X_I,X_E)}{\E X_E}.
\]
To second order $\Cov(X_I,X_E)=\sigma^2P_{IE}$, and the result agrees with the second-order formula of Section 4. Per unit noise intensity the correction is $+456$ at $I_\sigma=1.6$, $+65.5$ at 2.5 and $+15.8$ at 4, so at intensity $10^{-4}$ it is below 0.05 on a mean of 2.5. At $I_\sigma=2.5$ the simulated shift divided by $\sigma^2$ is 70.8, 66.9 and 66.0 at $\sigma=0.02$, 0.01 and 0.005 (Euler--Maruyama, step 0.005), approaching the predicted value. Like the variance, the correction grows towards the end of the branch, where it is $+13{,}781$ at $I_\sigma=1.15$; this is one more sign of the approaching loss of Regime 2b that Corollary 2 points to.

\emph{A population of hosts.} We drew 4000 hosts with $d_T$, $\beta$, $d_I$ and $d_E$ each within $\pm10\%$ of its value and $I_\sigma$ uniform on $[1.5,3]$, all on the immune branch (spectral abscissa between $-0.458$ and $-0.102$), and, as for the bathtub, sampled the Gaussian law of Proposition 2 with the same standard normal draws at every intensity. Without noise the standard deviation of $X_I$ is 0.14 in every quintile of $I_\sigma$, from the spread of $d_E$. At intensity $10^{-4}$ it falls from 0.281 in the lowest quintile to 0.171 in the highest. A Brown--Forsythe test [20] of equal variances gives $p=5\times10^{-37}$ (without noise $p=0.85$), and the rank correlation of $I_\sigma$ with the size of the fluctuation $|X_I-X_I^*|$ is $-0.32$ ($p=2\times10^{-97}$). This is the signature of Corollary 2, strongest where Regime 2b is weakest.

\subsection{The Ras--Raf--Mek--Erk pathway}
The model of Shin et al.\ [13], as simplified in [2], is a cascade from an input $I$ through active Ras, Raf and Mek to Erk, with negative feedback from Erk to Ras. Under saturation the Erk equation becomes $\dot X_e\approx k_{me}X_m-F_ek_{Fe}$, an integrator, and Ras, Raf and Mek perfectly adapt to $I$. The dynamic influence graph is one cycle through all four states, so by Corollary 1 every pair of the four is joined by a bidirected edge once there is process noise.

We used the published settings for the conditional-independence simulations of [2]: $I$ uniform on $[0.9,1.1]$, the rates $k_{Is},k_{sr},k_{rm},k_{me}$ uniform on $[1.0,1.1]$, and the remaining constants at their baseline values, which include $K_e=1.2$ and $k_{Fe}=1.2$, and drew 3000 units.

\emph{Regime 2b.} Every draw is in Regime 2b, with spectral abscissa between $-0.099$ and $-0.040$, so the slowest units need about 25 time units to relax. Whether data taken at a fixed time after stimulation, as in the time-course data of Lun et al.\ [10] analysed in [2], count as equilibrium data depends on how model time maps to experimental time, and the factor of 2.4 between the fastest and slowest relaxation rates means the answer can differ between cells. The margin depends on the parameter ranges. If $k_{Fe}$ is also drawn from $[1.2,1.3]$, as in the LCD simulations of [2], 356 of 3000 draws have no admissible equilibrium (the saturated equations put Raf$^*$ or Mek$^*$ outside $(0,1)$), so Regime 2a fails on the admissible domain, and among the remaining draws the spectral abscissa comes as close to zero as $-0.011$.

\begin{table}[t]
\centering
\caption{Protein pathway: independences of the Markov ordering graph [2], tested on 3000 simulated cells (Spearman partial correlation $r$, two-sided $p$). The ratio is the fluctuation standard deviation of Mek divided by its spread across cells.}
\small
\begin{tabular}{lcccc}
\toprule
Statement & no noise & $10^{-5}$ (ratio 0.21) & $10^{-4}$ (ratio 0.68) & $3\times10^{-4}$ (ratio 1.17)\\
\midrule
$I\ind$ Ras & 0.019 (0.30) & 0.015 (0.42) & 0.007 (0.70) & 0.000 (0.99)\\
$I\ind$ Mek & 0.016 (0.37) & 0.016 (0.38) & 0.014 (0.44) & 0.008 (0.64)\\
Erk $\ind$ Raf $\mid$ Ras & $-0.007$ (0.69) & $-0.021$ (0.25) & $-0.052$ ($5\times10^{-3}$) & $-0.063$ ($5\times10^{-4}$)\\
Erk $\ind$ Mek $\mid$ Ras & $-0.009$ (0.63) & 0.000 (0.98) & 0.029 (0.12) & 0.066 ($3\times10^{-4}$)\\
Ras $\ind$ Mek $\mid$ Raf & 0.045 (0.013) & $-0.010$ (0.57) & $-0.138$ ($2\times10^{-14}$) & $-0.185$ ($10^{-24}$)\\
Erk $\ind$ Mek $\mid$ Raf & $-0.023$ (0.22) & 0.019 (0.29) & 0.145 ($10^{-15}$) & 0.222 ($6\times10^{-35}$)\\
\bottomrule
\end{tabular}
\end{table}

\emph{Conditional independences.} Table 4 tests four conditional independences implied by the Markov ordering graph, together with the marginal independence of the input from Ras and Mek. We simulated each cell with the Euler--Maruyama method (step 0.01) for 150 time units, starting from the stationary law of Proposition 2 and using the same noise paths at every intensity. Without process noise all of them hold at the 1\% level, in agreement with the conditional-independence tests reported in [2]; Ras $\ind$ Mek $\mid$ Raf gives $p=0.013$, which reflects the use of rank partial correlation as a test for nonlinear relations. With noise of intensity $10^{-5}$ they still hold at this sample size. At $10^{-4}$, where the fluctuation of Mek has standard deviation 0.015, which is 0.68 of its spread across cells and 1.9\% of its mean, three of the four fail at the 1\% level and Erk $\ind$ Mek $\mid$ Ras gives $p=0.12$. At $3\times10^{-4}$, where the ratio is 1.17 and the fluctuation is 3.3\% of the mean, all four fail, at $p$-values between $5\times10^{-4}$ and $6\times10^{-35}$. Intrinsic noise in gene expression and signalling is usually much larger than this [6], but what decides the outcome is the ratio of fluctuation to the spread across cells, and here that spread comes from rates drawn within an interval of 10\%. The marginal independences of the input survive in correlation, as Proposition 4 predicts; the variance of Ras at fixed rates of 1.05 changes from 3.27 to 3.02 per unit noise as $I$ goes from 0.9 to 1.1, while its equilibrium value stays at 0.26727.

\emph{The saturation approximation.} We also solved the model with the exact Michaelis--Menten terms for Erk, with both Michaelis constants equal to $K$, all rates equal to 1 as in Appendix B of [2], and $T_e=5$, the value used in Section 5.1 of the preprint version of [2], so that active Erk stays below its total. The spread of Ras$^*$ over $I\in[0.9,1.1]$ is $4.6\times10^{-4}$ for $K=10^{-4}$, $1.4\times10^{-2}$ for $K=10^{-2}$ and $2.0\times10^{-2}$ for $K=0.1$, and the spectral abscissa is at most $-0.100$, $-0.095$ and $-0.084$. Adaptation is near-perfect, with an error that shrinks with $K$, as Proposition 1 predicts for a model in Regime 2b.

\subsection{The basic enzyme reaction}
Substrate $S$ binds enzyme $E$ to form a complex $C$, which releases product $P$:
\[
\dot X_S=k_0-k_1X_SX_E+k_{-1}X_C,\qquad \dot X_C=k_1X_SX_E-(k_{-1}+k_2)X_C,
\]
\[
\dot X_E=-\dot X_C,\qquad \dot X_P=k_2X_C-k_3X_P.
\]
The total enzyme $E_t=X_C+X_E$ is conserved; with the published initial conditions $E_t=1.75$. Blom and Mooij show that $X_P$ perfectly adapts to $k_1$ but that the conditions of their Theorem 1 are not met for this model [2].

\emph{Regime 2b on leaves.} The equilibrium is $X_C^*=k_0/k_2=1.25$, $X_E^*=0.5$, $X_P^*=k_0/k_3=0.4$ and $X_S^*=(k_{-1}+k_2)X_C^*/(k_1X_E^*)$; only $X_S^*$ depends on $k_1$. The full Jacobian has a zero eigenvalue for every $k_1$, from the conservation law, so the model is never in Regime 2a in the sense of Definition 1. On the leaf $X_C+X_E=1.75$, in the coordinates $(X_S,X_C,X_P)$, the spectral abscissa is $-0.048$ at $k_1=0.8$, $-0.234$ at $k_1=5$ and $-0.366$ at $k_1=10$, so the model is in Regime 2b on its leaf.

\emph{Existence on the leaf.} The initial conditions matter here. A positive equilibrium needs $X_E^*=E_t-k_0/k_2>0$, that is, $k_0<k_2E_t$. With the initial conditions of the preprint version of [2], $X_C(0)=X_E(0)=0.5$, the total enzyme is $1.0<k_0/k_2=1.25$ and no equilibrium exists. The substrate then grows without bound (to about 98 by $t=400$), the complex approaches $E_t$, and $X_P$ tends to $k_2E_t/k_3=0.32$ whatever $k_1$ is. The product is still insensitive to $k_1$ in the limit, but through saturation of the enzyme rather than through an equilibrium, and neither the equilibrium graphs nor Regime 2b apply. Checking for an equilibrium on the leaf separates the two cases.

\emph{Fluctuations.} With unit noise on $X_S$, $X_C$ and $X_P$ in leaf coordinates, the variance of the adapted product is 0.210 at $k_1=0.8$, 0.235 at $k_1=5$ and 0.252 at $k_1=10$ (Figure 3(b)); the variance of the complex, also adapted, rises from 0.149 to 0.597. The effect is milder than in the other examples, because the product sits downstream of the loop and filters its fluctuations, but it is present. The mean of the product, unlike that of $X_I$ in the viral model, stays at $k_0/k_3$ exactly under additive noise: adding the equations for $X_S$ and $X_C$ gives $\E[k_0-k_2X_C]=0$ at stationarity, so $\E X_C=k_0/k_2$, and the equation for $X_P$ is linear in $X_C$.

\subsection{The reaction network with a buffer node}
Ma et al.\ [11] found two classes of three-node enzyme networks that adapt robustly. Blom and Mooij analyse the first, negative feedback with a buffer node [2, Section 3.1.3]:
\begin{align*}
\dot X_A&=Ik_{IA}\frac{1-X_A}{K_{IA}+1-X_A}-F_Ak_{FAA}\frac{X_A}{K_{FAA}+X_A},\\
\dot X_B&=X_Ck_{CB}\frac{1-X_B}{K_{CB}+1-X_B}-F_Bk_{FBB}\frac{X_B}{K_{FBB}+X_B}\;\approx\;X_Ck_{CB}-F_Bk_{FBB},\\
\dot X_C&=X_Ak_{AC}\frac{1-X_C}{K_{AC}+1-X_C}-X_Bk_{BC}\frac{X_C}{K_{BC}+X_C},
\end{align*}
where the approximation holds when both terms of $\dot X_B$ are saturated, $1-X_B\gg K_{CB}$ and $X_B\gg K_{FBB}$. We use their parameter values: $k_{IA}=1.4$, $K_{IA}=0.8$, $F_A=1.1$, $k_{FAA}=0.9$, $K_{FAA}=1.2$, $k_{CB}=0.6$, $K_{CB}=10^{-4}$, $F_B=0.7$, $k_{FBB}=0.7$, $K_{FBB}=10^{-4}$, $k_{AC}=2.1$, $K_{AC}=1.5$, $k_{BC}=0.7$, $K_{BC}=0.6$.

Under the approximation the buffer node $B$ integrates the deviation of $X_C$ from $F_Bk_{FBB}/k_{CB}$, so $X_C^*=0.8167$ for every input, while $X_A^*$ increases with $I$ and $X_B^*=X_A^*k_{AC}g(X_C^*)/(k_{BC}h(X_C^*))$ follows it, with $g(x)=(1-x)/(K_{AC}+1-x)$ and $h(x)=x/(K_{BC}+x)$. In the equilibrium causal ordering graph of [2] the equation $f_B$ determines $X_C$ alone, $f_A$ determines $X_A$ from $I$, and $f_C$ then determines $X_B$. The Markov ordering graph is $I\to A\to B\leftarrow C$, and their Theorem 1 certifies that $X_C$ adapts.

\emph{Regime 2b.} The Jacobian of the approximate model is block triangular. Node $A$ decouples, with $J_{AA}<0$. The loop $(B,C)$ has
\[
J_{(B,C)}=\begin{pmatrix}0&k_{CB}\\ J_{CB}&J_{CC}\end{pmatrix},\qquad J_{CB}=-k_{BC}h(X_C^*)<0,
\]
\[
J_{CC}=X_A^*k_{AC}g'(X_C^*)-X_B^*k_{BC}h'(X_C^*)<0,
\]
so its trace is negative and its determinant $-k_{CB}J_{CB}$ is positive. The model is therefore in Regime 2b for every input at which the equilibrium exists, unlike the bathtub. The damping of the loop, however, is $J_{CC}$, and $J_{CC}$ is proportional to the input-driven level $X_A^*$, since $X_B^*$ is. As $I\to0$ the loop becomes an undamped oscillator. At $I=0.05$ the spectral abscissa is $-0.030$ and the slow eigenvalues have imaginary part 0.49, a ringing response with period about 13; at $I=1$ the abscissa is $-0.44$ and from $I\approx1.5$ the eigenvalues are real (Figure 5(b)). Adaptation holds at every input level, but at weak input it is slow and oscillatory.

\emph{The exact model.} With the exact Michaelis--Menten terms in $\dot X_B$ and $K_{CB}=K_{FBB}=10^{-4}$, as in [2], $X_C^*$ varies by $5.2\times10^{-4}$ over $I\in[0.25,10]$; with $K_{CB}=K_{FBB}=10^{-2}$ it varies by $3.9\times10^{-2}$. This is the near-perfect adaptation that Proposition 1 predicts.

\emph{Fluctuations.} Per unit noise, $\Var X_C$ falls from 14.7 at $I=0.05$ to 0.70 at $I=10$, a factor of 21, while $X_C^*=0.8167$ throughout (Figure 5(a)).

\emph{The mixed ordering graph.} $B$ and $C$ form a loop, so Corollary 1 joins them by a bidirected edge. Node $A$ is outside the loop but is a noisy ancestor of both $B$ and $C$, so Proposition 3 also allows $A\leftrightarrow B$ and $A\leftrightarrow C$, and all three are nonzero. The input enters $J_{AA}$ and, through $X_A^*$ and $X_B^*$, the row of $C$, so it modulates the variances of all three states (Figure 4).

\emph{Conditional independences.} We drew 4000 units with $I$ uniform on $[0.5,2]$ and $k_{IA}$, $k_{CB}$, $k_{AC}$ each within $\pm10\%$ of its value, and simulated the approximate model by the Euler--Maruyama method (step 0.01) for 80 time units, starting at equilibrium. Table 5 gives the results. Without noise the predictions of the Markov ordering graph hold, including the dependence of $A$ and $C$ given the collider $B$. The bidirected edge $A\leftrightarrow C$ is weak: the stationary correlation between the fluctuations of $A$ and $C$ stays below 0.1 over the inputs considered, and $A\ind C$ survives at every noise level we tried. The independences that fail are those in which conditioning on $A$ opens a path through a collider: $I\ind B\mid A$ fails from intensity $10^{-3}$ (path $I\to A\leftrightarrow B$), and $I\ind C\mid A$ fails at the 1\% level at $3\times10^{-3}$ (path $I\to A\leftrightarrow C$). The size of the fluctuation of $X_C$ about its unit's equilibrium, which only a simulation can compute, correlates with $I$ at every noise level ($r\approx-0.075$, $p\approx2\times10^{-6}$), as Proposition 4 predicts. At the largest intensity $I\ind X_C$ also weakens ($p=0.02$), which is consistent with the second-order shift of the mean noted after Proposition 4.

\subsection{The incoherent feedforward network}
The second class of Ma et al.\ is an incoherent feedforward loop with a proportioner node, which Blom and Mooij treat in their Appendix D:
\begin{align*}
\dot X_A&=Ik_{IA}\frac{1-X_A}{K_{IA}+1-X_A}-F_Ak_{FAA}\frac{X_A}{K_{FAA}+X_A},\\
\dot X_B&=X_Ak_{AB}\frac{1-X_B}{K_{AB}+1-X_B}-F_Bk_{FBB}\frac{X_B}{K_{FBB}+X_B}\;\approx\;X_Ak_{AB}-\frac{F_Bk_{FBB}}{K_{FBB}}X_B,\\
\dot X_C&=X_Ak_{AC}\frac{1-X_C}{K_{AC}+1-X_C}-X_Bk_{BC}\frac{X_C}{K_{BC}+X_C},
\end{align*}
with the first term of $\dot X_B$ saturated and the second linear. Since no parameter values are given for this network in [2], we keep the values of the $A$ and $C$ nodes from Section 8.5 and take $k_{AB}=0.05$, $K_{AB}=10^{-4}$, $F_B=1$, $k_{FBB}=10$ and $K_{FBB}=100$. Then $X_B^*=cX_A^*$ with $c=k_{AB}K_{FBB}/(F_Bk_{FBB})=0.5$, and $X_C^*=0.8386$ solves $k_{AC}g(X_C)=ck_{BC}h(X_C)$, whatever the input.

\emph{Theorem 1 and a rewriting.} In the equilibrium causal ordering graph, $f_A$ determines $X_A$ from $I$, $f_B$ determines $X_B$ from $X_A$, and $f_C$ determines $X_C$ from both, so there is a directed path from $I$ to $X_C$ and Theorem 1 of [2] does not certify adaptation, as they note. Adaptation comes from a cancellation that the structure does not record. Substituting $f_B$ into $f_C$ gives $X_A\bigl[k_{AC}g(X_C)-ck_{BC}h(X_C)\bigr]=0$, and for $X_A>0$ this is equivalent to
\[
f_C':\quad k_{AC}g(X_C)-ck_{BC}h(X_C)=0,
\]
an equation in $X_C$ alone. With $f_C'$ in place of $f_C$, the causal ordering puts $X_C$ and $f_C'$ in a cluster with no incoming edge from $I$, $X_A$ or $X_B$, and Theorem 1 of [2] applies to the rewritten system. This is the device that Blom and Mooij use for the enzyme reaction, where they replace $f_C$ by $f_S+f_C$, restricted to $X_A>0$ as their viral model is restricted to $X_I>0$. The rewriting also changes the Markov ordering graph. The original graph has the edge $A\to C$. In the rewritten graph $C$ has no endogenous parent, and its exogenous parents are $k_{AC}$ and $k_{AB}$, the latter shared with $B$ through $c$. The rewritten graph predicts $A\ind C$ and $I\ind C$ and a dependence between $B$ and $C$, and the data in Table 5 agree with it, so the original Markov ordering graph is not faithful to this equilibrium distribution.

\begin{figure}[t]
\centering
\includegraphics[width=408.5pt]{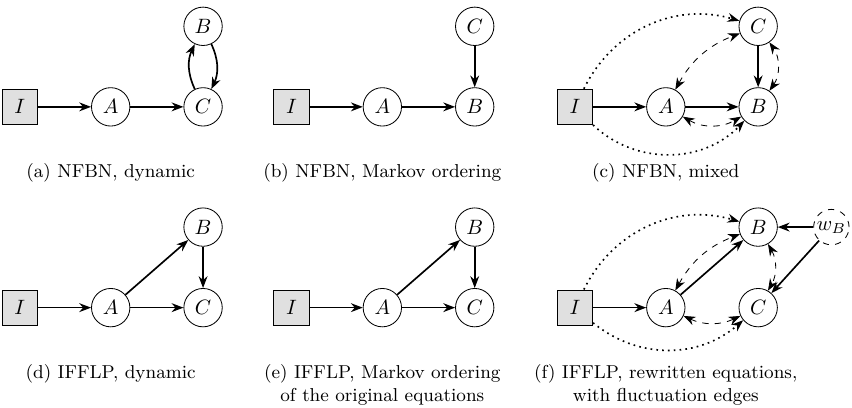}
\caption{The two networks of Ma et al.\ [11]. Top: negative feedback with a buffer node (NFBN). Bottom: incoherent feedforward loop with a proportioner node (IFFLP). Self-loops of the dynamic influence graphs and exogenous variables are not drawn, except $w_B$ (the rate $k_{AB}$) in (f), which is shared by $B$ and $C$ after the rewriting. Dashed: bidirected edges from process noise; dotted: modulation edges from the input (the modulation of $A$ coincides with its directed edge).}
\end{figure}

\emph{Regime 2b.} The network has no feedback. Its dynamic influence graph, $A\to B$, $A\to C$, $B\to C$ and self-loops, is acyclic, the Jacobian is lower triangular, and its eigenvalues are $J_{AA}$, $-F_Bk_{FBB}/K_{FBB}=-0.1$ and
\[
J_{CC}=X_A^*\bigl[k_{AC}g'(X_C^*)-ck_{BC}h'(X_C^*)\bigr].
\]
All three are negative wherever the approximation holds, so the network is in Regime 2b and cannot reach a Hopf point. But $J_{CC}$ is proportional to $X_A^*$, so the output relaxes at a rate that scales with the input-driven level of $A$: $J_{CC}=-1.01$ at $I=1.5$ and $-0.060$ at $I=0.05$, where it is the slowest mode. The integral loop of the buffer-node network slows down at weak input through loss of damping; the feedforward network slows down through loss of gain.

\emph{The exact model.} With the exact terms in $\dot X_B$, $X_C^*$ varies by $5.9\times10^{-4}$ over $I\in[0.25,10]$.

\emph{Fluctuations and the mixed ordering graph.} Per unit noise, $\Var X_C$ falls from 96 at $I=0.05$ to 0.94 at $I=10$, a factor of 100, while its mean stays at 0.8386 (Figure 5(a)). Corollary 1 does not apply, since there is no loop, but Proposition 3 still allows $A\leftrightarrow B$, $A\leftrightarrow C$ and $B\leftrightarrow C$, because $A$ is a noisy ancestor of $B$ and $C$ and $B$ of $C$. In a population of 4000 units ($I$ uniform on $[0.5,2]$, $k_{IA}$, $k_{AB}$, $k_{AC}$ within $\pm10\%$, 120 time units of simulation), $A\ind C$ again survives at every noise level, the dependence between $B$ and $C$ grows with the noise, $I\ind C\mid A$ fails at the 5\% level but not at 1\%, and the size of the fluctuation of $X_C$ correlates with $I$ at every noise level ($r=-0.12$, $p=4\times10^{-14}$).

\begin{figure}[t]
\centering
\includegraphics[width=455.5pt]{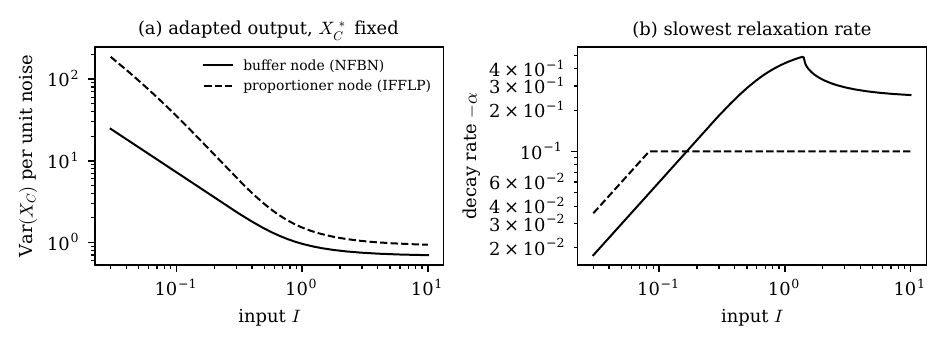}
\caption{The two reaction networks. (a) Stationary variance of the adapted output $X_C$ per unit noise; its equilibrium value does not depend on $I$. (b) Decay rate $-\alpha$ of the slowest mode. In the buffer-node network the integral loop loses damping as $I\to0$; in the feedforward network the output relaxes at a rate proportional to $X_A^*$, and for $I\gtrsim0.1$ the slowest mode is the linear decay of $B$.}
\end{figure}

\subsection{What the examples add}
For each example we state what the model describes, what Blom and Mooij establish, and what the present analysis adds.

\emph{Bathtub.} Inflow, water level, pressure and outflow, with the drain size as input. Blom and Mooij show that the outflow adapts and that the Markov ordering graph $X_I\to O\to P\to D$ has no causal reading in terms of interventions. Here the adaptation is shown to hold only for drain sizes below the Hopf point $I_K=1.894$, although their graphs are the same on both sides of it. Process noise joins level, pressure and outflow by bidirected edges and breaks two of the three conditional independences that their graph predicts at moderate noise, and the third at larger noise and the 5\% level. The variance of the outflow follows the drain size while its mean does not. Sampling the same tub fast compared with the loop removes the noise-induced dependence but not the spread across tubs. Table 3 compares the two analyses item by item.

\emph{Viral infection.} Target cells, infected cells and an immune response, with the supply of target cells as input. Blom and Mooij show that infected cells adapt, $X_I^*=2.5$. Here the adaptation is shown to exist only on the immune branch, $I_\sigma>1.05$, which ends at a transcritical point; below it the infected-cell level depends on the input. Their lowest simulated input lies close to that point and relaxes with time constant 58, and the variance of $X_I$ changes by a factor of 205 over the branch.

\emph{Ras--Raf--Mek--Erk.} A signalling cascade closed by negative feedback from Erk, with Erk an integrator under saturation. Blom and Mooij explain the reversed Mek--Raf orientation found by causal discovery and predict the LCD triples. Here all four proteins are shown to be confounded by fluctuations, so their predicted independences fail once the fluctuations are comparable to the spread across cells, which gives one reason why LCD results vary between data sets. The saturation approximation is justified for the exact model with an error of order $K$, and with the parameter ranges of their LCD simulations about 12\% of draws have no admissible equilibrium.

\emph{Enzyme reaction.} Michaelis--Menten kinetics with a conserved total enzyme and the binding rate as input. Blom and Mooij show that the product adapts although their Theorem 1 does not apply, and they rewrite the equilibrium equations to expose the structure. Here Regime 2b is defined on the leaf of conserved enzyme and verified there, the variance of the adapted product and complex is shown to depend on the input, and the condition $k_0<k_2E_t$ for a positive equilibrium is made explicit; with the preprint's initial conditions it fails, and the product settles by saturation rather than at an equilibrium.

\emph{Buffer-node network.} Three enzymes in which a saturated buffer node integrates the output error. Blom and Mooij certify adaptation with Theorem 1. Here the model is shown to be in Regime 2b for every input, with a damping that vanishes as the input does, so adaptation becomes slow and oscillatory at weak input. The exact model adapts to within $5\times10^{-4}$, fluctuations change the output variance by a factor of 21 across inputs, and in a population the predicted bidirected edge $A\leftrightarrow C$ is too weak to detect while the independences that condition on $A$ fail.

\emph{Feedforward network.} Three enzymes in which the input reaches the output by two paths of opposite sign. Blom and Mooij show that their Theorem 1 does not certify adaptation. Here a rewriting of the equilibrium equations, valid for $X_A>0$, makes the certificate apply and gives a Markov ordering graph that the data agree with, unlike the original one. The network has no feedback and is always in Regime 2b, but the output relaxes at a rate proportional to the input-driven level of $A$, and its variance changes by a factor of 100 across inputs.

Across the six examples, the equilibrium graphs of Blom and Mooij say which variables adapt and which independences hold among settled units. The additions concern the conditions under which those statements describe data: that the equilibrium is reached (bathtub, viral model, protein ranges, enzyme initial conditions), how fast it is reached (all six), and how fluctuations around it change the dependences (all six).

\begin{table}[t]
\centering
\caption{The two reaction networks: tests on 4000 simulated units (Spearman partial correlation $r$, two-sided $p$). The ratio is the fluctuation standard deviation of $X_C$ divided by the spread of $X_C^*$ across units. The last row uses each unit's equilibrium value, which is known only in simulation.}
\small
\begin{tabular}{lcccc}
\toprule
Statement & no noise & $10^{-4}$ & $10^{-3}$ & $3\times10^{-3}$\\
\midrule
\multicolumn{5}{l}{\emph{Buffer node (NFBN); ratios 0.21, 0.65, 1.15}}\\
$I\ind C$ & $-0.026$ (0.11) & $-0.029$ (0.07) & $-0.035$ (0.03) & $-0.036$ (0.02)\\
$A\ind C$ & $-0.025$ (0.12) & $-0.028$ (0.08) & $-0.028$ (0.07) & $-0.020$ (0.21)\\
$I\ind C\mid A$ & $-0.008$ (0.63) & $-0.007$ (0.64) & $-0.026$ (0.10) & $-0.046$ ($4\times10^{-3}$)\\
$I\ind B\mid A$ & 0.011 (0.49) & 0.014 (0.39) & 0.057 ($3\times10^{-4}$) & 0.093 ($4\times10^{-9}$)\\
$A$, $C$ given $B$ (dependent) & 0.786 & 0.736 & 0.493 & 0.308\\
$I$ versus $|X_C-X_C^*|$ & n/a & $-0.074$ ($2\times10^{-6}$) & $-0.075$ ($2\times10^{-6}$) & $-0.076$ ($10^{-6}$)\\
\midrule
\multicolumn{5}{l}{\emph{Feedforward (IFFLP); ratios 0.91, 2.86, 5.20}}\\
$I\ind C$ & 0.003 (0.87) & $-0.014$ (0.37) & $-0.018$ (0.25) & $-0.020$ (0.20)\\
$A\ind C$ & 0.005 (0.75) & $-0.011$ (0.50) & $-0.010$ (0.53) & $-0.007$ (0.68)\\
$I\ind C\mid A$ & $-0.014$ (0.37) & $-0.020$ (0.21) & $-0.033$ (0.04) & $-0.038$ (0.02)\\
$B$, $C$ (dependent) & $-0.289$ & $-0.370$ & $-0.570$ & $-0.651$\\
$A$, $C$ given $B$ (dependent) & 0.569 & 0.553 & 0.452 & 0.339\\
$I$ versus $|X_C-X_C^*|$ & n/a & $-0.119$ ($4\times10^{-14}$) & $-0.119$ ($5\times10^{-14}$) & $-0.120$ ($2\times10^{-14}$)\\
\bottomrule
\multicolumn{5}{c}{\footnotesize Rows marked dependent are predicted dependences; all have $p<10^{-75}$.}
\end{tabular}
\end{table}

\section{Consequences for causal discovery}
Constraint-based algorithms such as PC, FCI and LCD read causal structure from conditional independences [4, 16]. Blom and Mooij showed that, for perfectly adapted systems at equilibrium, the independences follow the Markov ordering graph rather than the causal mechanism, so edges can appear reversed. The mixed ordering graph adds two effects.

First, fluctuations in a feedback loop join every pair of its variables by a bidirected edge (Corollary 1). A triple $(C,X,Y)$ found by LCD needs $C\ind Y\mid X$, and this fails when $X$ and $Y$ share a fluctuating loop. In the generic case LCD stays sound, because it reports a triple only when the independences hold, but it finds fewer triples, and which triples it finds depends on the balance between fluctuation and parameter spread in each data set. This offers one explanation, alongside those discussed in [2], for the dependence of their LCD results on the data set and on implementation details. Algorithms that allow latent confounding, such as FCI [19], should report the bidirected edges, and Proposition 3 predicts where. It predicts where they can appear, not how strong they are: in the buffer-node network the edge $A\leftrightarrow C$ is present but undetectable at our sample size. The bidirected edges follow the dynamic influence graph rather than the equilibrium causal ordering graph, so fluctuations carry information about the transient pathways that perfect adaptation removes from the equilibrium graph, which Blom and Mooij expose with a soft intervention (their Theorem 2). A bidirected edge has no direction, and whether time-lagged covariances recover one is left open.

Second, inputs that do not move the mean of a variable can still change its law (Proposition 4). Independence tests based on correlation miss this dependence, and the Markov ordering graph declares the variables independent. The mixed ordering graph keeps the dependence as a modulation edge.

For an analysis of equilibrium data from a feedback system we suggest four checks.
\begin{enumerate}
\item Check Regime 2b at the operating points of interest, and not only unique solvability. In a parametric model this is an eigenvalue computation.
\item Compare the expected size of intrinsic fluctuations with the spread of equilibria across units. If the fluctuations are not small compared with the spread, use the mixed ordering graph rather than the Markov ordering graph.
\item Compare the time between stimulus and measurement with the slowest relaxation time $1/|\alpha|$ over the population, remembering that in both reaction networks this time grows without bound as the input falls.
\item Look for the signature of Corollary 2: a mean that does not move with the input and a variance that does.
\end{enumerate}

\section{Scope and open problems}
All results here are local: they concern a single attracting equilibrium and small noise. Several cases need more than the local expansion.
\begin{itemize}
\item \emph{Multistability.} A system with several attracting equilibria satisfies Regime 2b at each of them but fails global unique solvability. The equilibrium reached depends on history, and noise causes rare transitions on the time scales of [8].
\item \emph{After a Hopf point.} In a nonlinear system a supercritical Hopf bifurcation produces a stable limit cycle rather than unbounded growth. The equilibrium causal ordering then describes a state that is never occupied. A limit cycle is itself a NAIM, and a causal description built on it, with phase as a slow variable, is an open problem.
\item \emph{Branch changes.} At a transcritical point, as in the viral model, the attracting equilibrium moves to another branch with different equilibrium equations. A causal ordering that follows the attracting branch would need the equations of all branches.
\item \emph{Large noise and non-Gaussian laws.} The mixed ordering graph rests on the Gaussian approximation of Proposition 2. A global Markov property for the mixture over units, and for strongly nonlinear fluctuations, remains to be proved.
\end{itemize}
The examples are simulations of the published models, with parameter values of our choosing for the feedforward network. Applying the four checks of Section 9 to the single-cell data of [10, 12] is the natural next step.

\section*{Reproducibility}
The numbers in Section 8 come from \ scripts that accompany the paper: \texttt{bathtub.py}, \texttt{viral.py}, \texttt{protein.py}, \texttt{protein\_full.py}, \texttt{enzyme.py}, \texttt{sampling.py}, \texttt{ma\_analysis.py}, \texttt{ma\_population.py} and \texttt{figs.py}, with the shared modules \texttt{common.py}, \texttt{protein\_model.py} and \texttt{ma\_models.py}. Stationary covariances are solved with \texttt{scipy.linalg.solve\_continuous\_lyapunov}, and equilibria with bracketed root finding. For the bathtub, the viral model, the buffer-node network and the enzyme, parameter values are those of the published version of [2]; for the protein pathway, the published ranges for the conditional-independence simulations.

\section*{Acknowledgment}
The authors used Claude (Anthropic) for editorial and verification assistance, including symbolic and numerical checks of the stated results and language editing. The framework, results and conclusions are the authors' own. All suggested material was reviewed and verified by the authors, who take full responsibility for the content.

\end{document}